\documentclass[
reprint,
nofootinbib,
amsmath,
amssymb,
aps,
twocolumn,
pra,
floatfix
]{revtex4-2}

\usepackage{comment}

\usepackage{amsmath,amssymb}
\usepackage{graphicx}
\usepackage{booktabs}
\usepackage{dcolumn}
\usepackage{xcolor}
\usepackage[colorlinks=true,linkcolor=blue!50!black,citecolor=blue!50!black,
            urlcolor=blue!50!black]{hyperref}

\graphicspath{{figs/}}

\makeatletter
\newcommand{\mathlayout}{%
  \ifdim\columnwidth<\textwidth
    \expandafter\@firstoftwo
  \else
    \expandafter\@secondoftwo
  \fi}
\makeatother

\begin{document}

\title{Equilibrium vortex entry and core splitting in rotating two-component condensates}

\author{Mert \c{S}ulam}
\email{sulam@itu.edu.tr}
\affiliation{Department of Physics Engineering, Istanbul Technical University, 34469 Maslak, Istanbul, Türkiye}

\author{Ahmet Levent Suba\c{s}\i}
%\email{alsubasi@itu.edu.tr}
\affiliation{Department of Physics Engineering, Istanbul Technical University, 34469 Maslak, Istanbul, Türkiye}

\author{Ege \"Ozg\"un}
%\email{egeozgun@hacettepe.edu.tr}
\affiliation{Department of Physics Engineering, Hacettepe University, 06800 Ankara, Türkiye}

\author{Nadir Ghazanfari}
%\email{nadir.ghazanfari@istinye.edu.tr}
\affiliation{Department of Electrical and Electronics Engineering, Istinye University, 34485 Istanbul, Türkiye}

\date{\today}

\begin{abstract}
We study equilibrium vortex entry in a rotating, quasi-two-dimensional Bose-Einstein condensate whose two components have equal masses, populations, and intracomponent couplings and share the same harmonic trap. By comparing rotating-frame Gross-Pitaevskii energies, we construct the phase diagram for the first few vortices as a function of rotation frequency and the ratio of intercomponent to intracomponent coupling. For attractive intercomponent coupling, the ground-state problem reduces exactly to that of a single condensate with an effective interaction strength. Vortices therefore enter in pairs, one in each component, with coincident cores. For every repulsive coupling studied, we find a finite interval of rotation frequencies in which only one component has a vortex. A Hellmann-Feynman calculation shows that this interval opens linearly with weak intercomponent repulsion. As the intercomponent repulsion approaches the intracomponent repulsion, the interval narrows and closes in the equal-coupling limit. Near this limit, the two condensates move in opposite directions before vortices enter. A separated vortex pair is favored both below and above the single-vortex interval. At weak intercomponent repulsion, the two cores can still coincide when the second vortex enters. Over most of the repulsive range studied, increasing the intracomponent repulsion narrows the interval at fixed ratio of intercomponent to intracomponent coupling. It also lowers the coupling ratio at which the pair enters with separated cores. The Bogoliubov-de Gennes analysis shows that above this coupling ratio, a small displacement of the two cores in opposite directions lowers the rotating-frame energy of the coincident pair. Over much of the repulsive range studied, the next state contains three vortices. At the weakest intracomponent coupling studied, their arrangement at entry changes from a line to a triangle as the intercomponent repulsion increases. A further increase favors a direct transition from one vortex in each component to two in each.
\end{abstract}

\maketitle

\section{Introduction}
\label{sec:intro}

In a Bose-Einstein condensate, the superfluid velocity is proportional to the gradient of the condensate phase, so the flow is irrotational wherever the phase is smooth. However, a condensate can carry angular momentum through quantized vortices. Around a singly quantized vortex, the phase winds by \(2\pi\) and the condensate density vanishes at the core~\cite{Onsager1949,FEYNMAN195517,Gross1961}. In a harmonically trapped interacting condensate, rotation favors a vortex through the angular momentum term in the rotating-frame energy. The critical rotation frequency for the first vortex is reached when the vortex and vortex-free states have equal rotating-frame energies~\cite{fetter2001, Pethick2008, Pitaevskii2016,Dalfovo1996}.

In a mixture, the circulation can be distributed between the two components ~\cite{schweikhard2004,eto2011,Bargi2007,Kasamatsu2005}. When the populations are unequal, the vortex belonging to the minority component can reach the trap center first~\cite{christensson2008}. 
In the Thomas-Fermi regime, the critical frequency for the first vortex has been calculated for two disk-shaped clouds of unequal radii. The vortex first appears in the component with the larger radius~\cite{aftalion2012}. The same study examined the interaction between a vortex in one component and a density peak in the other.
Early experiments with two repulsively interacting internal states of $^{87}\mathrm{Rb}$ demonstrated that one component can support a vortex while the other fills its core~\cite{matthews1999,anderson2000}. For attractive intercomponent interactions, theoretical studies have shown that the two components can support a united vortex, with a singly quantized vortex of the same circulation in each component and coincident cores~\cite{kuopanportti2019}.

The influence of intercomponent interactions is well established when both condensates contain many vortices that form lattices \cite{mueller2002, kasamatsu2003, kuopanportti2012}. For a rapidly rotating mixture with attractive intercomponent interactions, two components form triangular vortex lattices with coincident cores~\cite{mueller2002}. For weak repulsion, the two triangular lattices are displaced relative to one another. As the repulsion increases, rhombic, square, and rectangular lattices can become energetically favorable~\cite{mueller2002,kasamatsu2003,ZHANG2014154}. Interlaced square lattices have also been observed experimentally~\cite{schweikhard2004}. 

At rotation frequencies below the onset of a vortex lattice, the first vortices can enter the two components together or in succession. For repulsive intercomponent interactions, previous work has determined when a centered pair with coincident cores becomes energetically favorable relative to the vortex-free state and when it becomes locally stable~\cite{srinivasan2025}. Bogoliubov-de Gennes (BdG) calculations and time evolution have also been used to study the dynamical splitting of composite vortices~\cite{kuopanportti2019}. Establishing the order of entry requires comparing the energies of the vortex-free state, a state with a vortex in only one component, and a state with one vortex in each component. In the latter, allowing the cores to separate can lower the frequency at which the pair becomes energetically favorable.

Here we study how intercomponent coupling affects the rotation frequency at which each component acquires its first vortex in a quasi-two-dimensional symmetric mixture with equal masses, fixed and equal populations, and equal intracomponent interaction strengths. We construct the phase diagram for the first few vortices by comparing rotating-frame Gross-Pitaevskii (GP) energies as we vary the rotation frequency and the intercomponent interaction. For attractive interactions, the ground-state problem reduces to that of a single condensate with a modified coupling, and vortices enter as coincident pairs. For every repulsive coupling studied, a state with a vortex in only one component occupies a finite frequency interval. Close to equal coupling strengths, vortices can already be present in both components below this interval. Comparing configurations with coincident and separated cores distinguishes the splitting of the two entry frequencies from a change in core geometry at fixed vortex numbers. We also examine how the entry frequencies depend on the intracomponent interaction strength.  We further show that, increasing the intercomponent repulsion can change the arrangement of a three-vortex state from a line to a triangle.

This paper is organized as follows. Section~\ref{sec:theory} introduces the model and defines the vortex configurations and critical rotation frequencies. Section~\ref{sec:energetic-diagram} presents the phase diagram, and Sec.~\ref{sec:vortex-configurations} examines the spatial arrangement of the vortex cores. We discuss our results and conclusions in Sec.~\ref{sec:discussion-conclusions}. Appendix~\ref{app:numerics} describes the numerical methods, and Appendix~\ref{app:bdg} the BdG analysis.

\section{Model and Vortex Configurations}
\label{sec:theory}
We consider a mixture of two Bose-Einstein condensates confined in a quasi-two-dimensional harmonic trap. The trap is isotropic in the $xy$ plane, with radial frequency $\omega_\perp$, and the system rotates about the perpendicular $z$ axis. The two components have equal atomic masses $M_1=M_2=M$ and particle numbers $N_1=N_2=N$, and experience the same trapping potential. The interactions between atoms are described by effective two-dimensional contact couplings $g_{11}$ and $g_{22}$ within each component and $g_{12}$ between components. We restrict this study to $g_{11}=g_{22}=g>0$, while allowing the intercomponent interaction to be either attractive or repulsive. This choice preserves the symmetry under exchange of the two condensates and allows us to separate the effects of intercomponent coupling from those of population or mass imbalance.

We measure lengths in units of the radial oscillator length $a_\perp=\sqrt{\hbar/(M\omega_\perp)}$, single-particle energies in units of $\hbar\omega_\perp$, and angular frequencies in units of $\omega_\perp$. The dimensionless condensate wave functions $\psi_j(\mathbf r)$, with densities $n_j=|\psi_j|^2$ for $j=1,2$, are normalized individually according to $\int n_j\,\mathrm d^2r=1$. With this convention the dimensionless intracomponent interaction strength is $U=gN/(\hbar\omega_\perp a_\perp^2)$. We express the intercomponent coupling through the ratio
\begin{equation}
    \alpha=\frac{g_{12}}{\sqrt{g_{11}g_{22}}}=\frac{g_{12}}{g}.
    \label{eq:alpha}
\end{equation}
For tight harmonic axial confinement with frequency $\omega_z$ and axial oscillator length $a_z$, $g_{jk}=\sqrt{8\pi}\,\hbar^2a_{jk}/(Ma_z)$ where $a_{jk}$ denote the corresponding s-wave scattering lengths. Thus $U=\sqrt{8\pi}\,Na/a_z$ with $a=a_{11}=a_{22}$. The two-dimensional description requires $a\ll a_z$ and $\sqrt{U(1+\alpha)/\pi}\ll\omega_z/\omega_\perp$.

We restrict the calculations to $-1<\alpha<1$, i.e. the mean-field stability range of the homogeneous miscible mixture. In this range, the coefficients of the quadratic interaction energy for total-density and relative-density fluctuations are proportional to $1+\alpha$ and $1-\alpha$, respectively~\cite{hoshenoy1996,timmermans1998}. In the homogeneous mixture, the relative-density mode softens as $\alpha$ approaches unity, and phase separation is favored for $\alpha>1$. The total-density mode softens as $\alpha$ approaches $-1$, and the uniform mixture is unstable to total-density fluctuations for $\alpha<-1$.

In a frame rotating at angular frequency $0\leq\Omega<1$, the mean-field energy in units of $N\hbar\omega_\perp$ takes the form
\begin{equation}
    \begin{aligned}[b]
    \mathcal F[\psi_1,\psi_2]
      &=\sum_{j=1}^2\int\mathrm d^2r\,\Bigl[
        \begin{alignedat}[t]{1}
        &\frac12|\nabla\psi_j|^2+V(r)n_j
        \mathlayout{\\ &}{}
        {}+\frac U2 n_j^2-\Omega\,\psi_j^*L_z\psi_j\Bigr]
        \end{alignedat}
      \mathlayout{\\ &}{}
      {}+\alpha U\int\mathrm d^2r\,n_1n_2 ,
    \end{aligned}
    \label{eq:rotating-energy}
\end{equation}
where $V(r)=r^2/2$ and $L_z=-i\partial_\varphi$ is the angular momentum operator in units of $\hbar$. Thus, $\mathcal F=\mathcal E-\Omega\mathcal L$, where $\mathcal E$ is the laboratory-frame energy and
\begin{equation}
    \mathcal L=\sum_{j=1}^2\int\mathrm d^2r\,\psi_j^*L_z\psi_j.
    \label{eq:angular-momentum}
\end{equation}
With each condensate wavefunction normalized to unity, $\mathcal L$ is the total angular momentum in units of $N\hbar$. Therefore, an axisymmetric component with a centered, singly quantized co-rotating vortex contributes one unit to $\mathcal L$, and a centered singly quantized vortex in each component gives $\mathcal L=2$.

Stationarity of Eq.~\eqref{eq:rotating-energy} at fixed particle numbers gives the coupled GP equations,
\begin{equation}
    \left[h_\Omega+U\bigl(n_j+\alpha n_k\bigr)\right]\psi_j
    =\mu_j\psi_j,\qquad j\ne k,
    \label{eq:gp}
\end{equation}
where $h_\Omega=-\nabla^2/2+V(r)-\Omega L_z$, and $\mu_j$ is the chemical potential of component $j$. For an axisymmetric stationary state with a definite integer winding number $m_j$ about the trap center, the wave functions can be expressed as
\begin{equation}
    \psi_j(r,\varphi)=f_j(r)e^{im_j\varphi}.
    \label{eq:axisymmetric-ansatz}
\end{equation}
Taking the radial amplitudes $f_j$ real and substituting this ansatz into Eq.~\eqref{eq:gp} gives
\begin{equation}
    \begin{aligned}[b]
    \Bigg[ &{-}\frac12\left(\frac{\mathrm d^2}{\mathrm d r^2}
      +\frac1r\frac{\mathrm d}{\mathrm d r}-\frac{m_j^2}{r^2}\right)
      +\frac{r^2}{2}-\Omega m_j
      \mathlayout{\\ &}{}
      {}+U\bigl(f_j^2+\alpha f_k^2\bigr)\Bigg]f_j=\mu_j f_j .
    \end{aligned}
    \label{eq:radial-gp}
\end{equation}

When the components share the same spatial wave function, we can choose their phases so that $\psi_1=\psi_2=\phi$. For this family of configurations, Eq.~\eqref{eq:rotating-energy} reduces to
\begin{equation}
    \begin{aligned}[b]
    \mathcal F[\phi,\phi]=2\int\mathrm d^2r\,\Bigl[
      &\frac12|\nabla\phi|^2+V|\phi|^2
      \mathlayout{\\ &}{}
      {}+\frac{U(1+\alpha)}2|\phi|^4-\Omega\phi^*L_z\phi\Bigr].
    \end{aligned}
    \label{eq:symmetric-reduction}
\end{equation}
For either sign of $\alpha$, the energy of a common wave function is twice the single-condensate energy at $U_+=U(1+\alpha)$. For attractive coupling, Sec.~\ref{sec:energetic-diagram} shows that a state of this form attains the ground-state energy. This reduction also applies to non-axisymmetric common wave functions, as in the two-vortex state for $\alpha<0$, where each component has two off-center vortex cores that coincide pairwise with those of the other component.

In physical units, the circulation of the laboratory-frame velocity $\mathbf v_j$ around a closed contour $\mathcal C$ is determined by the phase winding of component $j$,
\begin{equation}
    \oint_{\mathcal C}\mathbf v_j\cdot\mathrm d\boldsymbol\ell
    =\frac{2\pi\hbar}{M}\,m_j ,
    \label{eq:circulation}
\end{equation}
where $m_j$ is the net winding number enclosed by a positively oriented contour along which $\psi_j$ is nonzero. For an axisymmetric state of the form given in Eq.~\eqref{eq:axisymmetric-ansatz}, $m_j\hbar$ also gives the angular momentum per particle of component $j$. A displaced vortex retains its quantized circulation, but the angular momentum about the trap axis depends on the position of its core and need not be quantized.

\begin{figure}[t]
\centering

\includegraphics[width=\linewidth,height=0.53\textheight,keepaspectratio]{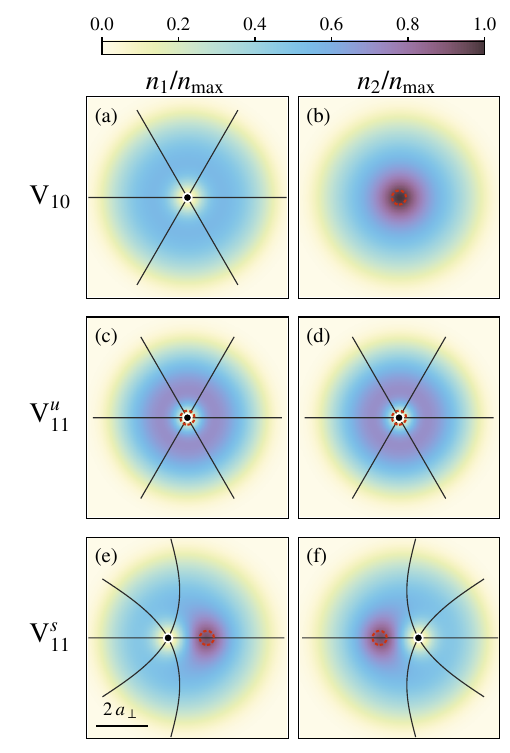}

\caption{\label{fig:composite-configurations}%
Component densities and phases for a single vortex (a,b), a united pair (c,d), and a separated pair (e,f). All panels are at $U=100$: $\mathrm V_{10}$ at $\alpha=0.60$ and $\Omega=0.33$ (a,b), $\mathrm V_{11}^{u}$ at $\alpha=0.06$ and $\Omega=0.52$ (c,d), and $\mathrm V_{11}^{s}$ at $\alpha=0.60$ and $\Omega=0.39$ (e,f). The left and right columns show component 1 and component 2, respectively. Color shows the normalized condensate density profile. Black curves trace contours of constant phase. Filled dots show cores in the displayed component and dashed rings show core in the other component. The markers coincide in (c,d).}
\end{figure}

We denote a vortex configuration by $\mathrm V_{m_1m_2}$. The configurations that appear below are listed in Table~\ref{tab:configurations}. For the singly quantized, corotating vortices considered here, $m_j$ counts the vortices in component $j$ when the contour encloses all its cores. Except near $\alpha=1$, where we use the local total density (Appendix~\ref{app:num-near1}), a vortex is counted only if its core lies inside the radius at which the density of its component falls to $5\%$ of its peak. Phase singularities in the dilute wings beyond this radius, ghost vortices~\cite{chaika2023}, carry negligible angular momentum and are not counted. Configurations related by exchanging the components, such as $\mathrm V_{10}$ and $\mathrm V_{01}$, have the same energy. Figure~\ref{fig:composite-configurations} shows how core filling distinguishes a single vortex, a united pair, and a separated pair in component-resolved images.
\begin{table}[!htbp]
\centering
\caption{\label{tab:configurations}Vortex configurations considered in this work, with the number of vortices in components 1 and 2 and the arrangement of the cores. Configurations obtained by exchanging the components are degenerate.}
\setlength{\tabcolsep}{4pt}
\renewcommand{\arraystretch}{1.10}
\begin{tabular}{lcl}
\toprule
Label & Vortices & Cores\\
\midrule
$\mathrm V_{00}$ & 0, 0 & none\\
$\mathrm V_{00}^{d}$ & 0, 0 & clouds displaced in opposite directions\\
$\mathrm V_{10}$ & 1, 0 & centered, filled by other component\\
$\mathrm V_{11}^{u}$ & 1, 1 & united, coincident at the center\\
$\mathrm V_{11}^{s}$ & 1, 1 & separated, displaced to opposite sides\\
$\mathrm V_{21}$ & 2, 1 & line or triangle\\
$\mathrm V_{22}$ & 2, 2 & united ($\alpha<0$), separated ($\alpha>0$)\\
\bottomrule
\end{tabular}
\end{table}

For an axisymmetric state, Eqs.~\eqref{eq:angular-momentum} and~\eqref{eq:axisymmetric-ansatz} give $\mathcal L=m_1+m_2$. At fixed winding, rotation shifts the chemical potentials by $-\Omega m_j$ while preserving the radial profiles. The rotating-frame energy on each such branch is therefore
\begin{equation}
    \mathcal F_{m_1,m_2}(\Omega)
    =\mathcal E_{m_1,m_2}-\Omega(m_1+m_2),
    \label{eq:united-branch-energy}
\end{equation}
where $\mathcal E_{m_1,m_2}$ is the energy of that axisymmetric stationary state at $\Omega=0$. When the cores are displaced, both their positions and the density profiles can change with $\Omega$. In this case we solve two-dimensional GP for each rotation frequency.

Solving for the crossing frequencies of the three centered branches using Eq.~\eqref{eq:united-branch-energy} gives
\begin{subequations}\label{eq:centred-thresholds}
\begin{align}
    \Omega_{c1} &= \mathcal E_{10}-\mathcal E_{00},
    \label{eq:first-centred-threshold}\\
    \Omega_{c2}^{u} &= \mathcal E_{11}^{u}-\mathcal E_{10},
    \label{eq:second-centred-threshold}\\
    \Omega_u &= \tfrac12(\mathcal E_{11}^{u}-\mathcal E_{00})
               =\tfrac12(\Omega_{c1}+\Omega_{c2}^{u}).
    \label{eq:united-threshold}
\end{align}
\end{subequations}
Here $\Omega_{c1}$ gives the crossing between the vortex-free state and the centered single vortex, $\Omega_{c2}^{u}$ the crossing between the centered single vortex and the united pair, and $\Omega_u$ the direct crossing between the vortex-free state and the united pair.

The frequency difference
\begin{equation}
    \Delta_{10}=\Omega_{c2}^{u}-\Omega_{c1}
    =\mathcal E_{11}^{u}-2\mathcal E_{10}+\mathcal E_{00}
    \label{eq:centred-splitting}
\end{equation}
determines whether an interval exists in which the single vortex is preferred among these three branches. For $\Delta_{10}>0$, $\mathrm V_{10}$ has the lowest energy throughout $\Omega_{c1}<\Omega<\Omega_{c2}^{u}$. 
For $\Delta_{10}<0$, $\mathrm V_{00}$ and $\mathrm V_{11}^{u}$ cross directly at $\Omega_u$. At that frequency the centered $\mathrm V_{10}$ lies above both by $-\Delta_{10}/2$.
In the decoupled limit, $\alpha=0$, the two components are independent and all three crossings coincide.

To obtain the equilibrium boundaries we compare the lowest rotating-frame energy found for each pair of vortex numbers, $\mathcal F_{m_1m_2}^{\min}$. When $\mathrm V_{11}$ follows $\mathrm V_{10}$, the second entry frequency satisfies
\begin{equation}
    \mathcal F_{10}^{\min}(\Omega_{c2},\alpha)
    =\mathcal F_{11}^{\min}(\Omega_{c2},\alpha),
    \label{eq:full-second-threshold}
\end{equation}
with $U$ held fixed. In the parameter range where the single vortex remains centered and the pair enters with separated cores, the transition occurs below the centered-branch crossing $\Omega_{c2}^{u}$. At higher rotation frequencies we compare $\mathrm V_{11}$ with the three-vortex state $\mathrm V_{21}$ and with $\mathrm V_{22}$, which has two vortices in each component. These frequencies determine the upper boundary of the first-vortex diagram in Fig.~\ref{fig:first-vortex-diagram}. Appendix~\ref{app:numerics} describes the numerical minimization and the determination of the crossings.

A vortex configuration can remain locally stable while another configuration becomes lower in rotating-frame energy. A displacement that lowers the rotating-frame energy to second order signals a local energetic instability. For axisymmetric states we examine these fluctuations using the BdG equations. A negative mode energy signals an energetic instability. A complex mode frequency signals a dynamical instability, as found in studies of coincident vortices in binary condensates~\cite{kuopanportti2019,berti2023}. For a mode with a real frequency, the sign of its rotating-frame energy is given by the sign of the product of its rotating-frame frequency and its Bogoliubov norm~\cite{skryabin2000,berti2023}.

For a centered vortex, the displacement mode relates vortex precession to local energetic stability in a rotating trap~\cite{svidzinsky2000,Feder2001}. In a binary gas, core filling modifies the dependence of the free energy on vortex position and hence the precession frequency~\cite{GarciaRipoll2000,mcgee2001}. For the united pair, the displacement modes have azimuthal index $\ell=1$. The in-phase mode moves the two cores together, and the out-of-phase mode moves them in opposite directions. We denote by $\Omega_m$ the local energetic threshold for common displacement of the united pair on the attractive side and for displacement of the centered single vortex on the repulsive side. The relative-displacement threshold $\Omega_E$ marks the local energetic onset of core splitting at which the rotating-frame energy of the out-of-phase mode passes through zero. Appendix~\ref{app:bdg} gives the BdG equations and the mode conventions.
For an axisymmetric stationary solution at fixed winding, rotation shifts the real part of the mode frequency by $-\ell\Omega$ and leaves the imaginary part unchanged.

\section{Phase Diagram for Vortex Entry}
\label{sec:energetic-diagram}

\begin{figure*}[!htbp]
\centering
\includegraphics[width=\textwidth]{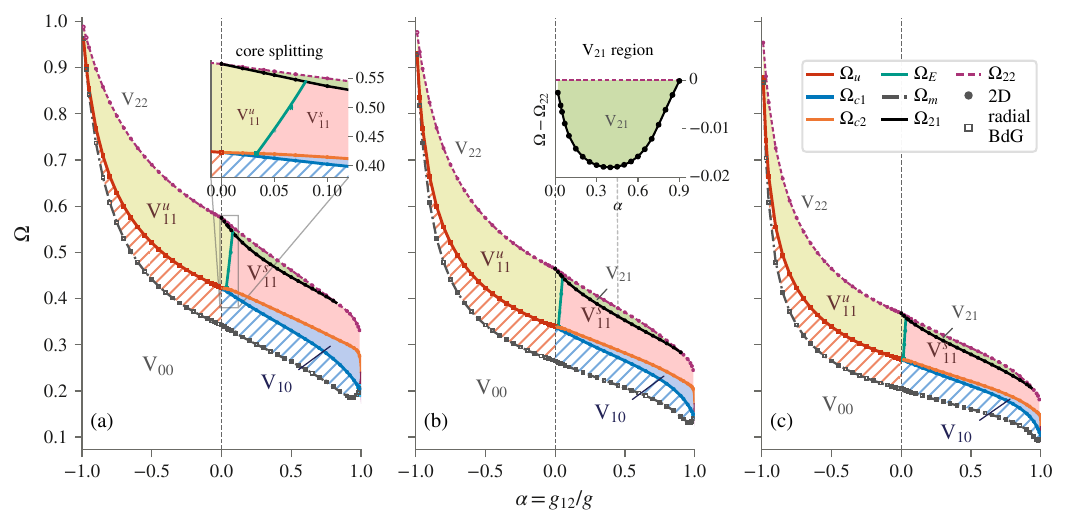}
\caption{\label{fig:first-vortex-diagram}
Vortex-entry phase diagrams for (a) $U=100$ ($R/\xi\approx11$), (b) $U=200$ ($R/\xi\approx16$), and (c) $U=400$ ($R/\xi\approx23$). Frequencies are in units of $\omega_\perp$. Filled circles denote two-dimensional results and open squares denote radial or BdG calculations. On the attractive side the two vortices enter together at $\Omega_u$. For repulsive coupling, $\mathrm V_{10}$ lies between $\Omega_{c1}$ and $\Omega_{c2}$ except near $\alpha=1$, where its lower boundary changes as shown in Fig.~\ref{fig:near-alpha1}. The hatched strip above $\Omega_m$ marks local stability of the relevant centered vortex state while $\mathrm V_{00}$ has lower energy. In inset (a), the green relative-displacement line $\Omega_E(\alpha)$ delineates united and separated vortex core states $\mathrm V_{11}^u$ and $\mathrm V_{11}^s$. The solid black curve gives the entry of $\mathrm V_{21}$ from $\mathrm V_{11}$ ($\Omega_{21}$) and is drawn only where $\mathrm V_{21}$ enters before $\mathrm V_{22}$; its last segment is interpolated to the point where it meets $\Omega_{22}$. The dashed magenta curve gives $\Omega_{22}$, the entry of $\mathrm V_{22}$, from $\mathrm V_{11}$, or from $\mathrm V_{21}$ where $\mathrm V_{21}$ enters first. The lower envelope of $\Omega_{21}$ and $\Omega_{22}$ bounds the $\mathrm V_{11}$ region. The solid colors indicate the lowest-energy configurations among those compared. We did not determine the upper boundary of $\mathrm V_{22}$. The inset in (b) shows the $\mathrm V_{21}$ region relative to $\Omega_{22}$, from $\Omega_{21}-\Omega_{22}$ to zero. Figure~\ref{fig:near-alpha1} resolves the single-vortex interval down to $1-\alpha=10^{-5}$.}
\end{figure*}

A vortex becomes energetically favorable when the reduction in rotating-frame energy due to its angular momentum offsets the cost of forming it. In a symmetric two-component condensate, the intercomponent interaction determines whether vortices enter both components simultaneously or one component acquires a vortex before the other. Fig.~\ref{fig:first-vortex-diagram} shows how the entry sequence depends on $\alpha$ and $\Omega$ for $U=100$, $200$, and $400$. 
To compare cloud sizes for the three values of $U$, we use the vortex-free condensate at $\alpha=0$ as a reference. In the Thomas-Fermi approximation its chemical potential is $\mu_{\rm TF}=\sqrt{U/\pi}$. In oscillator units the cloud radius is $R=\sqrt{2\mu_{\rm TF}}$ and the central healing length is $\xi=1/\sqrt{2\mu_{\rm TF}}$, giving $R/\xi=2\sqrt{U/\pi}$. At each rotation frequency we compare the rotating-frame energies of the competing configurations, allowing the densities and vortex positions to relax at fixed population in each component (Sec.~\ref{sec:theory} and Appendix~\ref{app:numerics}). We note that each component has a separately conserved population, so a redistribution of particles between components is excluded from our minimization.

At $\alpha=0$, the two condensates are independent copies of the same single-component system. At the first-vortex threshold, $\mathrm V_{00}$, $\mathrm V_{10}$, and $\mathrm V_{11}^{u}$ are degenerate. Likewise, at the one-to-two-vortex threshold for each component, $\mathrm V_{11}^u$, $\mathrm V_{21}$, and $\mathrm V_{22}$ are degenerate. Intercomponent coupling lifts these degeneracies.

For attractive coupling, $\alpha<0$, the entry sequence follows directly from the energy functional. Let $S_{U_+}[\psi]$ denote the rotating-frame GP functional of a single condensate at the same $\Omega$, with unit normalization and coupling $U_+=U(1+\alpha)$. For any $\alpha$, Eq.~\eqref{eq:rotating-energy} can be written as
\begin{equation}
    \begin{aligned}[b]
    \mathcal F[\psi_1,\psi_2]
      &=S_{U_+}[\psi_1]+S_{U_+}[\psi_2]
      \mathlayout{\\ &}{}
      {}-\frac{\alpha U}{2}\int (n_1-n_2)^2\,\mathrm d^2r\,.
    \end{aligned}
    \label{eq:formation-attractive-decomposition}
\end{equation}
For $\alpha<0$, the last term penalizes any difference between the two densities. 
Choosing the same single-condensate minimizer for both components, up to constant phases, minimizes the first two terms and makes the last term vanish. The ground-state energy is therefore
\begin{equation}
    \mathcal F_{\min}(U,\alpha,\Omega)
    =2S_{U_+}[\phi] ,
    \label{eq:formation-attractive-minimum}
\end{equation}
where $\phi$ minimizes $S_{U_+}$. A vortex in only one component leaves an unmatched core and raises the energy above this minimum. The first equilibrium transition is therefore directly from $\mathrm V_{00}$ to the united pair $\mathrm V_{11}^{u}$. Its frequency $\Omega_u$ depends on $U$ and $\alpha$ only through $U_+$. At fixed $U$, stronger attraction reduces $U_+$ and shifts the transition to higher $\Omega$ over the range shown. Conversely, parameter pairs with the same $U_+$ have the same transition frequency. For example, $(U,\alpha)=(100,-0.50)$ and $(200,-0.75)$ both give $U_+=50$ and $\Omega_u\approx0.52$. As $\alpha\to-1^{+}$, the effective coupling $U_+$ tends to zero and the first-vortex threshold approaches the radial trap frequency, i.e. $\Omega_u\to1$. At $\alpha=-1$, the common ground state is that of an ideal condensate and remains vortex-free for every $\Omega<1$.

For repulsive coupling, $\alpha>0$, atoms of one component can partly fill a vortex core in the other. If the second component also develops a vortex at that position, both densities vanish at the core. To see how this affects the first two entry frequencies for $V_{10}$ and $V_{11}$, consider the centered branches at weak coupling. At fixed $U$ and $\Omega$, the Hellmann-Feynman relation~\cite{Hellmann1937,Feynman1939,ChernyShanenko2002} on a stationary branch $X$ gives $\partial_\alpha\mathcal F_X=U I_X$, where $I_X=\int n_1^{(X)}n_2^{(X)}\,\mathrm d^2r$. Let $n_0$ and $n_v$ be the vortex-free and centered single-vortex densities of one uncoupled condensate. Expanding Eq.~\eqref{eq:centred-splitting} about $\alpha=0$ gives
\begin{align}
    \Delta_{10}(\alpha)
    &=\mathcal E_{11}^{u}-2\mathcal E_{10}+\mathcal E_{00}\nonumber\\
    &=\alpha U\int (n_v-n_0)^2\,\mathrm d^2r
      +\mathcal O(\alpha^2).
    \label{eq:formation-linear}
\end{align}
The integral is strictly positive. Weak repulsion therefore gives $\Omega_{c1}<\Omega_{c2}^{u}$ and opens an interval in which $\mathrm V_{10}$ has lower energy than both $\mathrm V_{00}$ and $\mathrm V_{11}^{u}$. The coefficient of $\alpha$ also explains why the interval narrows with increasing $U$ near the uncoupled limit. 

The ordering of the centered crossings extends beyond weak coupling. In $\mathrm V_{00}$ and $\mathrm V_{11}^{u}$, the two components have identical density profiles. In $\mathrm V_{10}$, the vortex-free component can occupy the region depleted by the vortex. Equation~\eqref{eq:formation-attractive-decomposition} shows that this density difference lowers the energy for repulsive coupling. Even if each component retains its single-condensate profile at $U_+$, the energy of $\mathrm V_{10}$ already lies below the mean energy of the $\mathrm V_{00}$ and $\mathrm V_{11}^{u}$. Allowing the densities to relax can only strengthen this preference. A higher rotation frequency is therefore required to place a second vortex at the same center than to introduce the first. The corresponding energy bounds are derived in Appendix~\ref{app:num-analytic}.

When the cores are free to move, we find a finite equilibrium $\mathrm V_{10}$ interval at every positive $\alpha < 1$ sampled. At weak repulsion the second vortex enters at the center, forming $\mathrm V_{11}^{u}$. Once the separated pair $\mathrm V_{11}^{s}$ is preferred at entry, the second transition occurs at $\Omega_{c2}<\Omega_{c2}^{u}$. 
Increasing $U$ narrows the single-vortex interval over most of the repulsive range studied. Close to $\alpha = 1$ the widths become comparable.

Within the $\mathrm V_{11}$ region, the same overlap governs how repulsion changes the energy difference between the united and separated pairs. Where both stationary configurations exist, $\partial_\alpha(\mathcal F_{11}^{s}-\mathcal F_{11}^{u})=U(I_{11}^{s}-I_{11}^{u})$ at fixed $\Omega$. Thus, wherever the separated pair has the smaller overlap, increasing the repulsion lowers its energy relative to that of the united pair. The relative-displacement mode gives the local splitting boundary $\Omega_E$. At second vortex entry the onset obtained from this mode agrees, within numerical resolution, with the onset found by relaxing the two cores. In the inset of Fig.~\ref{fig:first-vortex-diagram}(a), the cores are separated below this line and united above it within the $\mathrm V_{11}$ region.

The upper boundary of the $\mathrm V_{11}$ region is determined by comparing its lowest rotating-frame energy with those of $\mathrm V_{21}$ and $\mathrm V_{22}$. At fixed $U$ and $\alpha$, the solid black curve in Fig.~\ref{fig:first-vortex-diagram} gives the crossing
\begin{equation}
    \mathcal F_{21}^{\min}(\Omega_{21})
    =\mathcal F_{11}^{\min}(\Omega_{21}).
    \label{eq:diagram-higher-crossings}
\end{equation}
The dashed magenta curve gives the first frequency $\Omega_{22}$ at which $\mathrm V_{22}$ becomes energetically favored over both competing states. At this boundary,
\begin{equation}
    \mathcal F_{22}^{\min}(\Omega_{22})
    =\min_{X\in\{11,21\}}\mathcal F_X^{\min}(\Omega_{22}),
    \label{eq:equilibrium-22}
\end{equation}
where the minimum is taken over the available branches. Where both crossings exist, the upper edge of $\mathrm V_{11}$ is $\min(\Omega_{21},\Omega_{22})$. Component exchange maps $\mathrm V_{21}$ to $\mathrm V_{12}$ at the same energy. We denote their common crossing with $\mathrm V_{11}$ by $\Omega_{21}$. 
We also tested states with two vortices confined to one component, including a doubly quantized central core. None lowered this boundary in our search.

For $\alpha<0$, Eq.~\eqref{eq:formation-attractive-minimum} requires the second vortex to enter both components simultaneously. Thus $\mathrm V_{22}$ replaces $\mathrm V_{11}^{u}$ directly, forming two spatially separated composite vortices, each with coincident cores in the two components. For $\alpha>0$, $\mathrm V_{21}$ enters first over much of the range studied. In determining $\mathcal F_{21}^{\min}$, we compare the linear and bent three-vortex configurations discussed in Sec.~\ref{sec:vortex-configurations}. The $\alpha$ interval, in which $\mathrm V_{22}$ replaces $\mathrm V_{11}$ directly shrinks for larger $U$ values.

\begin{figure}[!htbp]
\centering
\includegraphics[width=\linewidth]{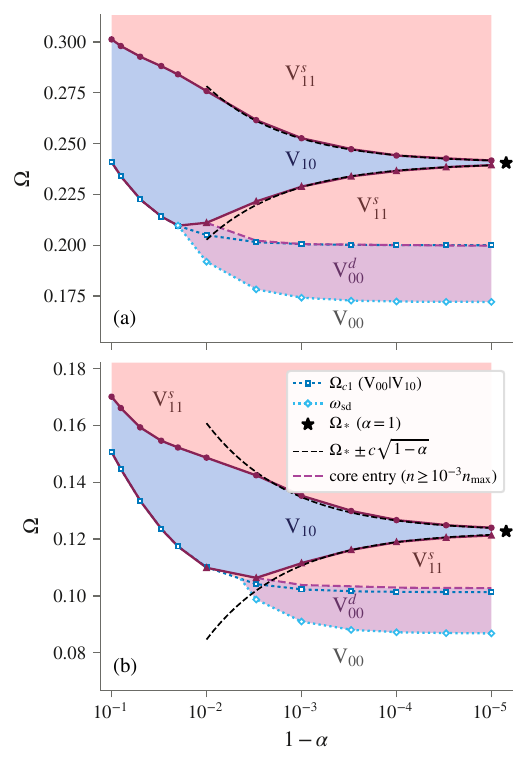}
\caption{\label{fig:near-alpha1}%
The single-vortex interval and the region below it near $\alpha=1$ for (a) $U=100$ and (b) $U=400$. Triangles and circles mark the lower and upper edges of $\mathrm V_{10}$, respectively. Blue squares give $\Omega_{c1}$, and light-blue diamonds the spin-dipole frequency $\omega_{\rm sd}$ of $\mathrm V_{00}$ where it lies below $\Omega_{c1}$. The purple region is the displaced vortex-free state $\mathrm V_{00}^{d}$, bounded by $\omega_{\rm sd}$ and the dashed core-entry line, at which the cores of $\mathrm V_{11}^{s}$ reach a total density of $10^{-3}$ of its maximum, $n_{\rm max}$. The dashed line is interpolated between the mapped points, and its continuation to the point where $\mathrm V_{00}^{d}$ meets $\mathrm V_{10}$ is a guide to the eye. The star marks $\Omega_*=\mu_v-\mu_s$ of the centered $\mathrm V_{10}$ at $\alpha=1$, and the dashed curves give $\Omega_*\pm c\sqrt{1-\alpha}$ with $c$ fitted for $1-\alpha\le10^{-3}$ (see Appendix~\ref{app:numerics}). The legend in (b) applies to both panels.}
\end{figure}

Close to the miscible-immiscible boundary ($\alpha=1$) the single-vortex interval narrows and the region below it changes character as shown in Fig.~\ref{fig:near-alpha1}. Both edges of the interval become crossings with the same separated-pair branch $\mathrm V_{11}^{s}$, whose cores lie near the center above the interval and move toward the edge of the cloud below it. At $\alpha=1$, the interaction energy depends only on the total density, as follows from Eq.~\eqref{eq:formation-attractive-decomposition}. Mixing the vortex and vortex-free wave functions of the centered $\mathrm V_{10}$ state then allows the two components to share its angular momentum at the same energy. A variational argument shows that both edges of the interval must approach $\Omega_*=\mu_v-\mu_s$, the difference between the laboratory-frame chemical potentials, if the interval persists up to $\alpha=1$ (Appendix~\ref{app:num-near1}). We find a finite interval down to $1-\alpha=10^{-5}$. Near unity, its two edges are well described by $\Omega_*\pm c\sqrt{1-\alpha}$ with $c\approx0.38$.

The spin-dipole mode of $\mathrm V_{00}$~\cite{bienaime2016} becomes energetically unstable at $\Omega=\omega_{\rm sd}$ provided $\omega_{\rm sd}<\Omega_{c1}$. The two clouds then move apart continuously, forming the displaced vortex-free state $\mathrm V_{00}^{d}$. As $\Omega$ increases, the two cores of $\mathrm V_{11}^{s}$ move into the cloud along the same branch. The line between $\mathrm V_{00}^{d}$ and $\mathrm V_{11}^{s}$ is therefore a crossover, and in this regime $\Omega_{c1}$ no longer marks a phase boundary. For $U=400$ the same structure appears from $1-\alpha\approx3\times10^{-3}$, where $\mathrm V_{00}^{d}$ meets $\mathrm V_{10}$ directly. Closer to $\alpha=1$ the interval again follows $\Omega_*\pm c\sqrt{1-\alpha}$ with nearly the same $c$ (Fig.~\ref{fig:near-alpha1}(b)). Experimental quasi-two-dimensional clouds can be larger still~\cite{yefsah2011}.

\section{Vortex Core Configurations}
\label{sec:vortex-configurations}

Within a region of fixed vortex numbers in Fig.~\ref{fig:first-vortex-diagram}, the positions of the cores can change with both $\alpha$ and $\Omega$. For $\mathrm V_{11}$, the two configurations are distinguished by the distance $d$ between the cores. In the united pair $\mathrm V_{11}^{u}$, both cores lie at the trap center. In the separated pair $\mathrm V_{11}^{s}$, they lie on opposite sides of the center along a diameter, and each condensate partly fills the vortex core of the other (see Fig.~\ref{fig:composite-configurations}). The orientation of the diameter is arbitrary in the isotropic trap. Intercomponent repulsion favors separation of vortices in different components of a uniform mixture~\cite{eto2011}. In the trap, core filling can lower the intercomponent interaction energy, while displacement also changes the confinement energy and the angular momentum about the trap axis.

For repulsive coupling, we determine where the pair first enters with separated cores by following the transition from $\mathrm V_{10}$ to $\mathrm V_{11}$ at $\Omega=\Omega_{c2}(\alpha)$. We denote the splitting threshold obtained by two-dimensional relaxation by $\alpha_s$. We displace the two cores slightly in opposite directions at $\Omega=\Omega_{c2}^{u}(\alpha)$ and follow their motion during relaxation. Below $\alpha_s$ the cores move toward each other, and above it they move apart. Over the range studied, increasing $U$ lowers the coupling ratio $\alpha_s$ at which the pair first enters with separated cores. An independent estimate, $\alpha_E$, follows from the out-of-phase $\ell=1$ Bogoliubov mode of the united pair. Its rotating-frame frequency vanishes at entry when $\Omega_E(\alpha_E)=\Omega_{c2}(\alpha_E)$. For each $U$, $\alpha_E$ lies within the bracket obtained by relaxation (Table~\ref{tab:composite-onsets} in Appendix~\ref{app:bdg}).

At fixed coupling, increasing the rotation frequency can bring the cores closer together. For $U=100$ and $\alpha=0.10$, the calculated separation decreases from $0.85\,a_\perp$ at entry to $0.68\,a_\perp$ at $\Omega=0.45$. For couplings at which $\Omega_E(\alpha)$ lies inside the $\mathrm V_{11}$ region, the two cores reunite at the trap center before the next vortex enters [Fig.~\ref{fig:first-vortex-diagram}(a)].

\begin{figure}[!htbp]
\centering

\includegraphics[width=\linewidth,height=0.52\textheight,keepaspectratio]{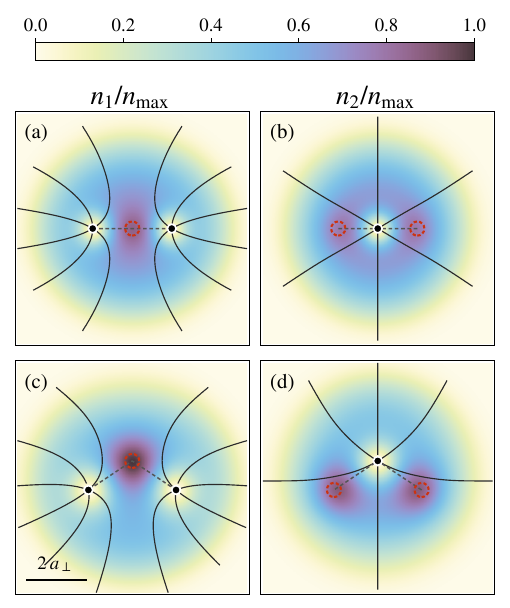}
\caption{\label{fig:three-vortex-configurations}%
Component-resolved densities and phases for three co-rotating vortices in a linear arrangement (a,b) and a bent arrangement (c,d). All panels are at $U=100$: linear arrangement at $\alpha=0.30$ and $\Omega=0.4895$ (a,b), bent arrangement at $\alpha=0.75$ and $\Omega=0.4050$ (c,d), each inside the $\mathrm V_{21}$ region, midway between the crossings of $\mathrm V_{21}$ and $\mathrm V_{22}$ with $\mathrm V_{11}$. The left column shows the two vortices in component~1 and the right column the single vortex in component~2. The configuration shown is $\mathrm V_{21}$, degenerate with $\mathrm V_{12}$ by exchange symmetry. Color gives the normalized condensate density and black curves trace contours of constant phase. Filled dots mark the cores in the displayed component and rings mark the positions of the cores in the other component. Dashed segments connect the core positions.} 
\end{figure}

With a second vortex in one component, the three cores of $\mathrm V_{21}$ can lie along a diameter or form a triangle. We compare the core positions along the crossing $\Omega_{21}(\alpha)$ with $\mathrm V_{11}$. At $U=100$ and $\alpha=0.30$, the three cores lie on a diameter, with the lone vortex at the trap center midway between the other two. In the bent configuration the lone core and the midpoint of the pair lie on opposite sides of the center, forming an isosceles triangle [Fig.~\ref{fig:three-vortex-configurations}]. We quantify the bending by the height of the isosceles triangle.

At $U=100$, the preferred arrangement of the three vortices changes from a line to a triangle between $\alpha=0.55$ and $0.60$. The change occurs at stronger repulsion as $U$ increases, reaching the interval $0.85$-$0.90$ at $U=400$. 
At $U=100$ and $\alpha=0.60$, the bent three-vortex state crosses $\mathrm V_{11}$ at $\Omega=0.43$, with triangle height $0.44\,a_\perp$. At $\alpha=0.85$, its height is $1.28\,a_\perp$ at its own crossing, $\Omega=0.39$, where $\mathrm V_{22}$ already has lower energy. Following the bent branch to $\Omega=0.40$, where the collinear branch crosses $\mathrm V_{11}$, gives a height of $1.31\,a_\perp$.

For $\mathrm V_{22}$, we compare the four core positions at $\alpha=\pm0.02$. At $\alpha=-0.02$, each core coincides with one in the other component, forming two composite vortices whose separation is that of the single condensate at coupling $U(1+\alpha)$, as the reduction of Eq.~\eqref{eq:formation-attractive-minimum} requires. At $\alpha=+0.02$, where $\mathrm V_{21}$ enters first and $\mathrm V_{22}$ becomes the ground state at $\Omega_{22}$, the two pairs lie along perpendicular diameters and the four cores form a square with alternating component labels. For both signs, increasing $U$ increases the distance between the two vortices in a given component, and every other relative orientation found by relaxation had higher rotating-frame energy.

\section{Discussion and Conclusions}
\label{sec:discussion-conclusions}

We studied the equilibrium entry of the first few vortices in a rotating, quasi-two-dimensional Bose-Einstein condensate whose two components have equal masses, populations, and intracomponent couplings and share a common harmonic trap. We determined how the interaction between the components affects the rotation frequency at which each component first acquires a vortex. Once both components carry circulation, we examined whether their vortex cores coincide or separate and how the arrangement changes as further vortices enter.

To construct the equilibrium phase diagram, we compared the rotating-frame GP energies of competing vortex configurations at fixed rotation frequency. For centered vortices, the radial solutions give the frequencies at which their energies cross. We then allowed the densities and core positions to relax in two dimensions so that configurations with displaced vortices could also compete. A BdG analysis provided an independent criterion for the stability of a coincident pair against a relative displacement of its cores.

For attractive intercomponent interactions, the ground-state problem reduces exactly to that of a single condensate with effective coupling $U(1+\alpha)$. Both components therefore acquire their first vortex at the same rotation frequency, with coincident cores. As the rotation frequency increases further, each component acquires a second vortex at the same frequency, producing two spatially separated composite vortices. Over most of the repulsive range studied, the first vortex enters one of the components while the other remains vortex-free. For centered configurations, the Hellmann-Feynman result shows that the two entry frequencies separate linearly at weak repulsion. A variational bound establishes their ordering beyond weak coupling. When the cores are free to move, the two-dimensional energy comparisons still give a finite single-vortex interval at every positive coupling sampled. Close to $\alpha=1$, the clouds first move apart in opposite directions. As the rotation frequency increases, two cores move in from the dilute edges of the clouds. The separated pair then gives way to a centered single vortex and reappears above the single-vortex interval. We find that the width of this interval decreases approximately as $\sqrt{1-\alpha}$, consistent with the variational bound in Appendix~\ref{app:num-near1}.

At weak intercomponent repulsion, the second vortex can enter at the center and the two cores then coincide despite their different entry frequencies. Away from the equal-coupling limit ($\alpha=1$), increasing the intracomponent repulsion narrows the single-vortex interval at fixed coupling ratio and lowers the ratio of intercomponent to intracomponent coupling needed for the pair to enter with separated cores. At the onset of separation, the Bogoliubov mode that moves the cores in opposite directions softens to zero frequency in the rotating frame. At fixed coupling, increasing the rotation frequency can bring the cores back together before another vortex enters. At higher rotation frequencies, a third vortex enters one of the components over much of the repulsive regime. For the weakest intracomponent coupling studied, increasing the intercomponent repulsion changes the arrangement of the three cores at entry from a line to a triangle. At still stronger repulsion, the state with two vortices in each component becomes favorable first, and the triangular state belongs to a competing branch. Where the three-vortex state enters first, its crossing with the four-vortex state determines $\Omega_{22}$.

These results complement earlier work on the same symmetric model. The two coreless configurations that compete here were identified as a skyrmion and a meron pair, degenerate at the SU(2) point~\cite{Kasamatsu2005}, and the many-vortex phase diagram was mapped for repulsive coupling~\cite{kasamatsu2003}. We determine the equilibrium entry frequencies at fixed, equal populations for attractive and repulsive interactions. The Thomas-Fermi threshold of Ref.~\cite{srinivasan2025} corresponds to $\Omega_u$, and our BdG calculations show that the dynamical instability associated with core splitting~\cite{kuopanportti2019} sets in at a coupling ratio $\alpha_d$ greater than the threshold $\alpha_E$ for energetic instability at entry.

The interaction symmetry assumed here is realized by the $|F=1,m_F=\pm1\rangle$ states of $^{23}$Na, which have equal intracomponent scattering lengths. The $m_F=0$ state is kept unpopulated by a negative quadratic Zeeman shift~\cite{seo2015,kim2021}. The scattering lengths quoted in Ref.~\cite{bienaime2016} give $(g-g_{12})/g\approx7\%$, and the spin-dependent scattering length used in Ref.~\cite{seo2015} implies about $3\%$, so $\alpha\approx0.93$-$0.97$. In this mixture a vortex in either component has been resolved by magnetization-sensitive imaging~\cite{seo2015,seo2016} and by absorption imaging of each component after Stern-Gerlach separation~\cite{seo2016,kim2021}, extending the component-resolved imaging of $^{87}$Rb mixtures~\cite{matthews1999,anderson2000}. Those experiments used nonrotating samples that are two-dimensional only for spin excitations~\cite{seo2015,kim2021}, with radii more than two orders of magnitude larger than the density healing length, compared with $R/\xi\approx11$-$23$ studied here, so they do not test the entry sequence. Such a test requires a rotating sample, prepared either by stirring or with a synthetic azimuthal gauge potential~\cite{chen2018b,liu2025}, in which the vortex content of each component is recorded as a function of $\Omega$. 
Where the first two vortices enter successively, the difference between their entry frequencies gives the width of the single-vortex interval. The core separation distinguishes a united from a separated pair. For $\omega_z=2\pi\times2$~kHz and $\omega_\perp=2\pi\times20$~Hz, the range $U=100$-$400$ corresponds to about $3\times10^3$-$1.3\times10^4$ atoms per component for $^{23}$Na with $a\approx54.5\,a_0$~\cite{knoop2011} and $9\times10^2$-$3.6\times10^3$ for $^{87}$Rb with $a\approx100\,a_0$~\cite{vankempen2002}, where $a_0$ is the Bohr radius. For these parameters the chemical potential stays below $\hbar\omega_z/6$. At $\alpha=0.90$, the single-vortex interval is $1.2$, $0.7$, and $0.4$~Hz wide for $U=100$, 200, and 400, respectively. 
Since the predicted frequencies are equilibrium energy crossings, a comparison with measured thresholds should account for the nucleation mechanism and the time allowed for equilibration~\cite{madison2001}.

\section*{Acknowledgements}
The authors used Anthropic's Claude (Opus 5.5) and OpenAI's ChatGPT (Astra 6.2), guided by task-specific prompts, to assist with the numerical analyses and the refinement of the manuscript.

\section*{Data availability}
The code, the processed results, the scripts that reproduce the figures from them, and the numerical values behind the statements of Appendices~\ref{app:numerics} and~\ref{app:bdg} are openly available on Zenodo~\url{https://doi.org/10.5281/zenodo.25133275}. The relaxed two-dimensional fields are not included because of their size; the archive documents how to regenerate them.

\appendix

\section{Numerical methods and analytical estimates}
\label{app:numerics}

 An energy crossing gives an equilibrium boundary only when the two states have the lowest energy among those compared.  Appendix~\ref{app:bdg} describes how we determine local stability.

\subsection{Numerical solutions of the GP equations}
\label{app:num-grids}

For $\mathrm V_{00}$, $\mathrm V_{10}$, and $\mathrm V_{11}^{u}$, rotation leaves the radial profiles unchanged. We solve Eq.~\eqref{eq:radial-gp} at $\Omega=0$ and obtain the centered crossings from Eq.~\eqref{eq:centred-thresholds}.
We use a centered finite-volume discretization with $N_r=1600$ annuli of width $\Delta r=14/N_r$ and evaluate the wave functions at $r_i=(i+1/2)\Delta r$, $i=0,\ldots,N_r-1$. 
The radial flux vanishes at the origin. We set $f_{N_r}=0$ at the first point outside the disk.
At each imaginary-time step of size $h$, we calculate both effective potentials from the same pair of densities and keep them fixed during the semi-implicit Euler update.
We normalize each component after each step using $\|f\|_r^2=2\pi\Delta r\sum_i r_i|f_i|^2$.

For displaced cores, we solve the GP equations on a periodic square. We include rotation by writing the GP operator as $T_x+T_y+W_j$. With $p_\nu=-i\partial_\nu$ and $k\ne j$, we have
\begin{equation}
\begin{aligned}
 T_x&=\tfrac12(p_x+\Omega y)^2,\quad
 T_y=\tfrac12(p_y-\Omega x)^2,\\
 W_j&=\tfrac12(1-\Omega^2)r^2+U(n_j+\alpha n_k).
\end{aligned}
\label{eq:app-planar}
\end{equation}
We take half steps under $T_x$ and $T_y$, a full step under $W_j$, and half steps under $T_y$ and $T_x$, in that order. We apply each kinetic term by a Fourier transform along the corresponding axis. We evaluate both densities immediately before applying $e^{-hW_j}$ and normalize each component at the end of the full step. Holding the densities fixed during the interaction step introduces an error of order $h$ in the stationary wave functions~\cite{chin2005}. 

In both solvers we stop the relaxation when the energy change between successive checks falls below a set tolerance relative to the energy. The time steps, grid sizes, and tolerances used for each calculation are listed in the data archive.

\subsection{Energy crossings and numerical accuracy}
\label{app:num-states}
\label{app:num-crossings}

We start $\mathrm V_{11}$ with coincident or separated cores and $\mathrm V_{21}$ with the cores on a line or at the vertices of a triangle. For $\mathrm V_{22}$ the two pairs initially make angles of $0^\circ$, $45^\circ$, or $90^\circ$ with each other. We add small complex noise before normalization.

We identify a vortex by the phase winding around a grid cell and locate its core by bilinear interpolation of the complex wave function. We use the $5\%$ density criterion of Sec.~\ref{sec:theory} except near $\alpha=1$, where we use the local total density (Appendix~\ref{app:num-near1}). We classify each state by its vortex numbers after relaxation and retain the lowest energy found for each configuration.

For each $U$ in Fig.~\ref{fig:first-vortex-diagram}, we consider 51 values of $\alpha$ between $-0.99$ and $0.99$. For attractive coupling, the two vortices enter together at $\Omega_u$. For repulsive coupling, we bisect the energy differences between $\mathrm V_{10}$ and each of the states $\mathrm V_{00}$ and $\mathrm V_{11}$ in two dimensions. We allow the two cores of $\mathrm V_{11}$ to coincide during relaxation. We use the midpoint of each final frequency interval. For all 26 positive couplings at each $U$, the radial value of $\Omega_{c1}$ lies at one end of the final interval, so the planar and radial values agree to within half its width. To determine which state replaces $\mathrm V_{11}$, we minimize the energies of $\mathrm V_{11}$, $\mathrm V_{21}$, and $\mathrm V_{22}$ with respect to the core positions. 

For two stationary states $a$ and $b$, let $\Delta\mathcal F=\mathcal F_b-\mathcal F_a$ and $\Delta\mathcal L=\mathcal L_b-\mathcal L_a$. Along either branch, $\mathrm d\mathcal F/\mathrm d\Omega=-\mathcal L$. Newton's method therefore gives the following estimate of the crossing frequency,
\begin{equation}
 \Omega_{\rm new}=\Omega+\frac{\Delta\mathcal F}{\Delta\mathcal L}.
 \label{eq:app-crossing}
\end{equation}
We iterate Eq.~\eqref{eq:app-crossing} for the crossings of $\mathrm V_{11}$ with $\mathrm V_{21}$ and $\mathrm V_{22}$ and of $\mathrm V_{21}$ with $\mathrm V_{22}$, relaxing both states at each new frequency. Once the correction is small, we confirm the crossing by a change of sign of $\Delta\mathcal F$ between two nearby frequencies on either side and interpolate linearly between them.

We compare all three energies on both sides of each crossing. For most of the couplings with $\alpha>0.90$, we located the crossing of $\mathrm V_{22}$ with $\mathrm V_{11}$ but no separate crossing of $\mathrm V_{21}$ with $\mathrm V_{11}$, and we assign direct entry into $\mathrm V_{22}$ on the basis of the configurations examined. At one of these couplings the three-vortex relaxation did not converge, so the assignment there is provisional. For half of the attractive couplings, we instead bisect the energy difference between $\mathrm V_{22}$ and $\mathrm V_{11}$, starting $\mathrm V_{22}$ with its two pairs at $45^\circ$ only, and interpolate linearly across the final interval. This start reaches the coincident pairs required by Eq.~\eqref{eq:formation-attractive-minimum} only after a long relaxation; where it had not done so, we used the Newton iteration with all three starting angles. As the reduction requires, the crossings obtained for different $U$ at equal $U_+$ agree.

With $H_j=h_\Omega+U(n_j+\alpha n_k)$ for $k\ne j$, the largest residual Euclidean norm $\max_j\|H_j\psi_j-\mu_j\psi_j\|_2$ decreases approximately linearly with $h$. Since the energy is stationary at fixed populations, a wave function error of order $h$ gives an energy error of order $h^2$. To estimate the resulting bias in a crossing frequency, we continue the relaxation of two pairs of competing states with two smaller time steps and extrapolate their energy difference linearly in $h^2$ to $\Delta\mathcal F(0)$. Dividing the change in $\Delta\mathcal F$ by $\Delta\mathcal L$, as in Eq.~\eqref{eq:app-crossing}, gives shifts of order $10^{-6}$ in the crossing frequencies.

\subsection{Ordering of the centered crossings}
\label{app:num-analytic}

We first consider the three centered configurations. The difference between the two crossing frequencies is
\begin{equation}
     \Delta_{10}=\Omega_{c2}^{u}-\Omega_{c1}
    =\mathcal E_{00}+\mathcal E_{11}^{u}-2\mathcal E_{10}.
\end{equation}

To determine its sign, we use Eq.~\eqref{eq:formation-attractive-decomposition} at $\Omega=0$. Let $S$ be the sum of the minimum energies of a single condensate with coupling $U_+=U(1+\alpha)$ for winding numbers zero and one. We denote the integral $\int(n_1-n_2)^2\,\mathrm d^2r$ by $D_+$ when we use these two single-condensate solutions and by $D_{10}$ when we use the coupled radial solution for $\mathrm V_{10}$.

For the coupled solution, the sum of the two single-condensate energies is at least $S$. Conversely, using the two single-condensate solutions as a trial state gives an upper bound on $\mathcal E_{10}$. Thus,
\begin{equation}
    S-\tfrac12\alpha U D_{10}\leq\mathcal E_{10}
    \leq S-\tfrac12\alpha U D_+ .
\end{equation}
Since $\mathcal E_{00}+\mathcal E_{11}^{u}=2S$, these bounds give $\alpha U D_+\leq\Delta_{10}\leq\alpha U D_{10}$. In both cases only the component with a vortex has zero density at the center. The densities therefore differ over a finite region around the core, so both integrals are positive and $\Delta_{10}$ has the sign of $\alpha$.

Equation~\eqref{eq:formation-linear} gives initial slopes $\Delta_{10}'(0)=0.156$, $0.116$, and $0.085$ for $U=100$, 200, and 400, respectively. The decrease with $U$ can be understood from the Thomas-Fermi estimates in Sec.~\ref{sec:energetic-diagram}. The density depletion at the center is $n_0(0)$ and the area of the core is of order $\xi^2$. Both decrease as $U^{-1/2}$. The contribution of the core to the slope is therefore of order $U n_0(0)^2\xi^2\propto U^{-1/2}$.

\subsection{Single-vortex interval near the miscibility boundary}
\label{app:num-near1}
Near $\alpha=1$, the same separated pair can compete with $\mathrm V_{10}$ at both boundaries. We locate each crossing independently. For seven values of $\epsilon=1-\alpha$ between $10^{-2}$ and $10^{-5}$, we start from eight configurations and also use solutions obtained at nearby rotation frequencies. At each frequency we compare the energy of $\mathrm V_{10}$ with the lowest energy among the other states,
\begin{equation}
    G(\Omega)=\mathcal F_{10}(\Omega)
    -\min_{X\ne10}\mathcal F_X(\Omega),
\end{equation}
where $X$ labels the other configurations found after relaxation. The single vortex is favored when $G<0$. We bisect at each sign change of $G$ and use the midpoint of the final interval. 

At $\epsilon=10^{-5}$, the energies of $\mathrm V_{11}^{s}$ and $\mathrm V_{10}$ are very close near both boundaries. Among the initial states is the centered single vortex rotated in component space, $\psi_1^{(0)}=v\cos\theta+s\sin\theta$ and $\psi_2^{(0)}=-v\sin\theta+s\cos\theta$, where $v$ carries the vortex and $s$ is vortex free. A normalized trial state with energy below that of the converged $\mathrm V_{10}$ excludes it as the ground state, whether or not the trial has itself converged, whereas the opposite conclusion requires every competitor to converge. This test does not by itself identify the competing minimum. At $\epsilon=10^{-5}$ the energy differences at the ends of the brackets are comparable to the error left by our standard tolerance. We therefore relaxed $\mathrm V_{10}$ and its close competitors again, with a much tighter tolerance, at both ends of every bracket at this $\epsilon$. 
This changed four of the six brackets by one evaluated frequency: two were widened and two were shifted inward.
We did not repeat this check for larger $\epsilon$, where at a few inner ends $\mathrm V_{10}$ lies below its competitors by less than the error found at $\epsilon=10^{-5}$.

Because the other component can fill a core near the cloud edge, we require a local total density of at least $10^{-3}$ of its maximum and equal phase windings on circles of radii $0.25$ and $0.5$ around the core. We identify $\mathrm V_{10}$ by a single vortex of winding number $+1$ within a half oscillator length of the trap center.

These crossings give the two edges of the single-vortex interval at each $\epsilon$. A variational argument constrains where the edges can lie as $\epsilon\to0$. To bound the width of the single-vortex interval, we use the centered $\mathrm V_{10}$ solution at $\alpha=1$. Let $v$ and $s$ be its normalized vortex and vortex-free wave functions, $E_*$ its minimum laboratory-frame energy within this winding sector, and $\mu_v$ and $\mu_s$ the corresponding laboratory-frame chemical potentials. We now keep $v$ and $s$ fixed and vary only their weights. For $|t|\leq1$, we take
\begin{equation}
     \psi_{1,2}=\frac{\sqrt{1+t}\,v\ \pm\sqrt{1-t}\,s}{\sqrt{2}} .
\end{equation}
At $t=0$, the two components share the angular momentum equally and have the same total density and energy as the centered $\mathrm V_{10}$ state. Varying $t$ changes the total angular momentum to $1+t$ while preserving both populations. At $\alpha=1$ the interaction energy depends only on the total density, $(1+t)|v|^2+(1-t)|s|^2$. Using the stationary GP equations, we obtain
\begin{equation}
\begin{aligned}
 \mathcal F_{\rm trial}(1,t)
 &=E_*-\Omega+(\Omega_*-\Omega)t+At^2,\\
 \Omega_*&=\mu_v-\mu_s,\\
 A&=\frac{U}{2}\int (|v|^2-|s|^2)^2\,\mathrm d^2r .
\end{aligned}
\label{eq:app-trial}
\end{equation}

For fixed wave functions, reducing $\alpha$ from 1 to $1-\epsilon$ lowers the laboratory-frame energy by $\epsilon U\int n_1n_2\,\mathrm d^2r$. Since $4n_1n_2\leq(n_1+n_2)^2$, this decrease is at most $\epsilon\mathcal E(1)/2$, where $\mathcal E(1)$ is the laboratory-frame energy of the same wave functions at $\alpha=1$. The laboratory-frame energy of the optimized centered single vortex is therefore at least $(1-\epsilon/2)E_*$. Its angular momentum is unity. If it is a ground state, its rotating-frame energy cannot exceed that of any trial state at the same $\alpha$. The trial energy in turn can only increase when we raise $\alpha$ to unity. Hence
\begin{equation}
    (1-\epsilon/2)E_*-\Omega
 \leq\mathcal F_{10}(\alpha)\leq\mathcal F_{\rm trial}(1,t).
\end{equation}
 
For $\Omega\ne\Omega_*$, we choose the sign of $t$ so that the linear term in Eq.~\eqref{eq:app-trial} lowers the energy. We then find
\begin{equation}
     |\Omega-\Omega_*|\leq A|t|+\frac{\epsilon E_*}{2|t|}.
\end{equation}
For sufficiently small $\epsilon$, the right-hand side is smallest at $|t|=\sqrt{\epsilon E_*/(2A)}\leq1$, giving
\begin{equation}
 |\Omega-\Omega_*|\leq\sqrt{2AE_*}\,\sqrt{1-\alpha}.
 \label{eq:app-closing}
\end{equation}
If the single-vortex interval persists up to $\alpha=1$, both edges must approach $\Omega_*$. Equation~\eqref{eq:app-closing} bounds their distance from $\Omega_*$. We obtain the width itself from the numerical crossings. We fit half the distance between the two numerical crossings to $c\sqrt{1-\alpha}$ for $1-\alpha\leq10^{-3}$ by least squares with zero intercept. 

\section{Bogoliubov-de Gennes analysis}
\label{app:bdg}
We use the BdG equations to determine when a small displacement lowers the rotating-frame energy. We consider the motion of a single core, the common and relative motion of two coincident cores, and the opposite displacements of the vortex-free clouds near $\alpha=1$.

We write a small perturbation of a stationary solution $\phi_j$ of Eq.~\eqref{eq:gp} as $\psi_j=e^{-i\mu_jt}(\phi_j+u_je^{-i\omega t}+v_j^*e^{i\omega^*t})$. Keeping terms linear in $u_j$ and $v_j$ in the time-dependent GP equations gives
\begin{equation}
 \begin{pmatrix} A&B\\-B^*&-A^*\end{pmatrix}
 \begin{pmatrix}u\\v\end{pmatrix}
 =\omega\begin{pmatrix}u\\v\end{pmatrix},
 \label{eq:bdg-matrix}
\end{equation}
where $u$ and $v$ are two-component amplitudes and
\begin{equation}
\begin{aligned}
 A_{jk}&=\biggl(h_\Omega-\mu_j+\sum_p U_{jp}|\phi_p|^2\biggr)
            \delta_{jk}\\
       &\quad+U_{jk}\phi_j\phi_k^*,\\
 B_{jk}&=U_{jk}\phi_j\phi_k .
\end{aligned}
\label{eq:app-bdg-entries}
\end{equation}
Here $U_{jj}=U$ and $U_{12}=U_{21}=\alpha U$. For $\mathrm V_{00}$ and $\mathrm V_{11}^{u}$, we choose $\phi_1=\phi_2=\phi$. The modes then separate into in-phase $(+)$ and out-of-phase $(-)$ sectors. Adding and subtracting their equations gives two independent problems with $U_\pm=U(1\pm\alpha)$ and
\begin{equation}
\begin{aligned}
 A_\pm&=h_\Omega-\mu+(U_++U_\pm)|\phi|^2,\\
 B_\pm&=U_\pm\phi^2 .
\end{aligned}
\label{eq:app-bdg-symmetric}
\end{equation}
In $\mathrm V_{10}$ only one component has a vortex. The two wave functions differ, and we solve Eq.~\eqref{eq:bdg-matrix} for all four amplitudes.

For a mode of azimuthal index $\ell$, the angular dependences of $u_j$ and $v_j$ are $e^{i(\ell+m_j)\varphi}$ and $e^{i(\ell-m_j)\varphi}$, respectively. We use the same radial grid $(N_r,r_{\max})$ for the stationary state and the modes, with $N_r$ cells and outer radius $r_{\max}$ (Appendix~\ref{app:num-grids}). Multiplying the radial amplitudes by $\sqrt r$ absorbs the radial integration weight. For each $\ell$, the matrix has dimension $2N_r\times2N_r$ for each of the two independent problems and $4N_r\times4N_r$ for $\mathrm V_{10}$.

At fixed winding, the rotating-frame frequency is $\omega_{\rm rot}=\omega_{\rm lab}-\ell\Omega$. For a real frequency, the sign of the energy change to second order is the sign of $\omega_{\rm rot}\mathcal N$, where $\mathcal N=\|\widetilde u\|^2-\|\widetilde v\|^2$ is the Bogoliubov norm.

\subsection{Local stability and vortex core splitting}
\label{app:num-splitting}

At $\Omega_m$, the energy cost of displacing a centered vortex changes sign. For $\alpha<0$ the two cores of $\mathrm V_{11}^{u}$ move together. For $\alpha>0$ the single core of $\mathrm V_{10}$ moves. In both cases the relevant $\ell=1$ mode has negative norm and positive laboratory-frame frequency. Its energy therefore changes from negative to positive as $\Omega$ increases through $\omega_{\rm lab}$.

To check $\Omega_m$ for $\mathrm V_{10}$, we displace the vortex along $x$ and follow it in imaginary time as in Appendix~\ref{app:num-grids}.  We then bisect the frequency interval between inward motion, in which the vortex returns to the center, and outward motion, in which it escapes. The radial value of $\Omega_m$ lies inside most of the planar intervals and close to the midpoint of each. In most cases the width of the interval is set by the smallest motion we can resolve.

For the united pair, the out-of-phase $\ell=1$ mode moves the cores in opposite directions. Its rotating-frame frequency vanishes at $\Omega_E=\omega_{\rm lab}$. When the cores separate continuously, the united and separated branches meet at the onset of splitting. At second entry we therefore have $\Omega_E(\alpha_E)=\Omega_{c2}^{u}(\alpha_E)=\Omega_{c2}(\alpha_E)$. For Fig.~\ref{fig:first-vortex-diagram} we interpolate the intersection of $\Omega_E$ and the entry boundary. 

At $\Omega=\Omega_{c2}^{u}(\alpha)$, we independently relax two cores initially placed symmetrically about the center. We bisect in $\alpha$ between decreasing and increasing core separation and take the midpoint as $\alpha_s$. For each $U$, a coarser and a finer planar grid give the same interval. It contains the value of $\alpha_E$ obtained by extrapolating the radial result to zero grid spacing (Table~\ref{tab:composite-onsets}). 

\begin{table}[tb]
\caption{\label{tab:composite-onsets}Onset of core splitting at
second entry. The planar estimate $\alpha_s$ is the midpoint
of the drift bracket. The radial estimate $\alpha_E$ follows
from the out-of-phase mode, extrapolated to zero radial grid spacing.}
\centering
\begin{tabular}{cccc}
\toprule
$U$ & Planar bracket & $\alpha_s$ & $\alpha_E$\\
\midrule
100 & $[0.0313,\,0.0375]$ & 0.0344 & 0.0337\\
200 & $[0.0219,\,0.0234]$ & 0.0227 & 0.0226\\
400 & $[0.0141,\,0.0156]$ & 0.0148 & 0.0144\\
\bottomrule
\end{tabular}
\end{table}

The first complex frequencies in the out-of-phase $\ell=1$ sector appear at $\alpha_d$. For each $U$ considered $\alpha_d>\alpha_E$. Thus, at entry, a small relative displacement can lower the energy of the united pair while the mode frequency is still real.

\subsection{Spin-dipole mode and displacement of the condensates}

In the vortex-free state $\mathrm V_{00}$, the out-of-phase $\ell=1$ mode with the spin-dipole frequency $\omega_{\rm sd}$ displaces the two clouds in opposite directions. We compare the onset of this displacement with the centered crossing $\Omega_{c1}$ and with the thresholds of higher angular modes. For each $\ell\geq1$, we take the lowest positive laboratory-frame frequency $\omega_\ell$ among the real, positive-norm modes in this sector. Its rotating-frame frequency vanishes at $\Omega=\omega_\ell/\ell$. We increase $\ell$ until $\omega_\ell/\ell$ has passed its minimum. For the couplings sampled away from $\alpha=1$, every such threshold lies above $\Omega_{c1}$, so the first vortex enters before any out-of-phase mode of $\mathrm V_{00}$ softens. Near $\alpha=1$, the spin-dipole frequency $\omega_{\rm sd}$ falls below $\Omega_{c1}$. 

Above $\omega_{\rm sd}$ a small displacement of the clouds in opposite directions lowers the rotating-frame energy. We initially shift the clouds along $x$ and follow the distance between their centers in imaginary time. We obtain the growth rate from the slope of the logarithm of the separation. A linear fit of this rate against $\Omega$ gives zero growth in close agreement with the BdG prediction.

We next compare the density profiles of the displaced state and the spin-dipole mode just above this threshold. Starting from one displaced state relaxed slightly above $\omega_{\rm sd}$, we independently relax the fields at several frequencies just above $\omega_{\rm sd}$. Here $f_0$ denotes the common radial amplitude of $\mathrm V_{00}$. To first order in the displacement, the density changes of the two components cancel in $n_1+n_2$ and add in $n_1-n_2$. For example, a shift of the common density $n_0=f_0^2$ by $\pm\delta$ along the $x$ axis gives
\begin{equation}
    n_1-n_2\simeq -2\delta\, n_0'(r)\cos\varphi ,
\end{equation}
where $n_0'(r)=\mathrm d n_0/\mathrm d r$. For the relaxed state we measure $\varphi$ from the line joining the two
cloud centers and extract the first cosine harmonic,
\begin{equation}
    D_{\rm GP}(r)=\frac{1}{\pi}\int_0^{2\pi}
    (n_1-n_2)\cos\varphi\,\mathrm d\varphi .
\end{equation}
This first harmonic measures the dipolar part of the density difference even when the clouds change shape. We evaluate it on annuli of equal radial width. The corresponding radial profile of the BdG mode is proportional to $D_{\rm BdG}(r)=f_0(r)(\widetilde u+\widetilde v)/\sqrt r$, where the factor $1/\sqrt r$ removes the radial weight introduced above.

We compare the profiles using the normalized overlap
\begin{equation}
     OL=\frac{(D_{\rm GP},D_{\rm BdG})}
 {\sqrt{(D_{\rm GP},D_{\rm GP})(D_{\rm BdG},D_{\rm BdG})}},
\end{equation}
where $(p,q)=\int p(r)q(r)\,r\,\mathrm dr$. The overlap exceeds $0.999$ at all frequencies studied, which lie just above $\omega_{\rm sd}$. The agreement in both the onset frequency and the density profile indicates that $\mathrm V_{00}^{d}$ develops continuously from the spin-dipole mode. The two vortex cores become visible only at higher rotation frequencies along the same branch.

\bibliography{refs}
\end{document}